\documentclass[11pt,a4paper]{article}
\usepackage{amsmath,amssymb}
\usepackage{jheppub}
\newcommand{\G}{\mathcal{G}}

\title{Gauge theory of gravity from the principal bundle viewpoint}

\author[a,b]{Tomi Koivisto}
\affiliation[a]{Laboratory of Theoretical Physics, Institute of Physics, University of Tartu,\\ W. Ostwaldi 1, 50411 Tartu, Estonia}
\affiliation[b]{National Institute of Chemical Physics and Biophysics,\\ R\"avala pst. 10, 10143 Tallinn, Estonia}

\emailAdd{tomi.koivisto@ut.ee}

\abstract{The gauge structure of metric teleparallel gravity was recently analysed in Trautman's framework [JHEP 05 (2026) 182]. The local translations were excluded from the pure gauge group by implicitly imposing the origin as an absolute element. Moreover, contrary to a claim of the analysis, a frame field can be obtained as a covariant derivative, and the Lorentz group can be a gauge group of gravity. Soldering does not obstruct this unless it is imposed as an absolute element. In the Spin(4) gauge theory the soldering form is the covariant derivative of a dynamical radius vector. This realises the gauge principle of Weyl and Yang in Trautman's framework: there are no absolute elements, the gauge group is the full automorphism group of the principal bundle, the pure gauge group is the local Spin(4), and the structure group is compact and semisimple. In teleparallel gravity, in contrast, the triviality of the pure gauge group is in line with the interpretation of the frame as a physical reference.}


\begin{document}
\maketitle
\flushbottom

\section{Introduction}

Trautman defined the gauge group $\G$ of a theory on a principal bundle $P$ as the group of automorphisms of $P$ that preserve the absolute elements~\cite{Trautman:1979mf}.\footnote{An absolute element is a geometric object without field equations, whose preservation restricts the automorphisms. The invariant tensors of the structure group, such as $\delta_{ab}$ and $\epsilon_{abcd}$ of Spin(4), are preserved by every automorphism of $P$ and impose no restriction.} The pure gauge group $\G_0$, the internal gauge symmetry, consists of the vertical automorphisms among them, those that map each fibre to itself. Reference~\cite{Brezina:2025dbc} applies this to the metric teleparallel equivalent of general relativity (TEGR), which has been formulated as a gauge theory of translations~\cite{Hayashi:1967se,Cho:1975dh}. The result is $\G\simeq\mathrm{Diff}\,M$ and a trivial $\G_0$, as in general relativity.

The status of TEGR as a gauge theory ``remains a subject of debate''~\cite{Brezina:2025dbc}. According to a common view, Yang's interpretation~\cite{Yang:1974kj} of Weyl's principle~\cite{Weyl:1929fm} has been superseded by Poincar\'e gauge gravity, its (metric-affine) extensions or (teleparallel) specialisations (see ref.~\cite{Blagojevic:2013xpa}, in particular its chapter~19), with energy and momentum understood as internal translation charges. A different view is supported here. The trivial role of internal translations in a gauge theory of gravity is shown in sections~\ref{sec:trans} and~\ref{sec:radius}, and a gauge theory without them, based on a dynamical soldering~\cite{Zlosnik:2018qvg,Koivisto:2025ryb} (see also, e.g., refs.~\cite{Wilczek:1998ea,Westman:2013mf,Wetterich:2021cyp}), is presented in section~\ref{sec:gauge}. The kinematical soldering in teleparallel gravity has a distinct physical interpretation, which is discussed in section~\ref{sec:tele}.

\section{The fate of the translations}\label{sec:trans}

Formally, it is simple to regard teleparallel gravity as a gauge theory of translations in Trautman's sense. On the bundle $AM$ of affine frames the canonical 1-form is $\beta^*\theta$, where $\theta$ is the canonical 1-form of the bundle $LM$ of linear frames and $\beta:AM\to LM$ forgets the origin of an affine frame. A local translation, a vertical automorphism $u$ of $AM$ with values in the translation group, satisfies $\beta\circ u=\beta$ and thus preserves $\beta^*\theta$. With $\theta$ as the only absolute element, the pure gauge group on $AM$ therefore consists of the local translations, and $\G/\G_0\simeq\mathrm{Diff}\,M$. The affine tangent spaces are then torsors of the translation group~\cite{Koivisto:2019ejt}, affine spaces without a preferred origin. What is missed in ref.~\cite{Brezina:2025dbc} is the role of the origin. There a connection $\tilde\omega$ on $AM$ is required to satisfy $\gamma^*\tilde\omega=\omega+\theta$, eq.~(C.8) there, with $\omega$ a linear connection and $\gamma:LM\to AM$ the canonical origin. This is an affine connection, as distinct from a generalised one~\cite{Kobayashi:1963}. It introduces the origin as a second absolute element, and since only the identity translation fixes a point of a torsor, $\G_0$ is then trivial.

Though the gauge theory of translations is a formal possibility, it is not physically motivated.\footnote{In Scholz's reconstruction of Weyl's distinction between physical and mathematical automorphisms~\cite{Scholz:2015yda}, a physical automorphism involves no non-dynamical background structure, that is, no absolute elements, and each of its degrees of freedom has a physically meaningful consequence.} The translations act trivially on the frame and on matter. They can be removed by fixing the origin without changing any field on the frame bundle, as shown below in section~\ref{sec:radius}.

\section{Cartan's radius vector}\label{sec:radius}

The position of the origin is described by an affine vector field $\chi^a$, a section of the associated affine bundle. Its role in the gauge description of gravity was emphasised by Trautman~\cite{Trautman:1973wy}. Section~3.3 of ref.~\cite{Brezina:2025dbc} considers
\begin{equation}
h^a{}_\mu = \partial_\mu\chi^a + B^a{}_\mu + \hat\omega^a{}_{b\mu}\chi^b\,, \label{h}
\end{equation}
eq.~(3.8) there, where $B^a$ is the translational potential and $\hat\omega^a{}_b$ the metric-teleparallel connection. The authors conclude that ``the left-hand side of (3.8) is not a frame field since the right-hand side is the covariant derivative of $\chi^a$''.

In ref.~\cite{Brezina:2025dbc} the $\chi^a$ are coordinates on the principal $T(4)$-bundle (footnote~9 there), not a field on spacetime. Pulling them back along a section gives precisely the affine vector field on spacetime. Under a local translation,
\begin{equation}
\chi^a\to\chi^a+\varepsilon^a\,,\qquad B^a\to B^a-D\varepsilon^a\,,\qquad e^a \equiv D\chi^a + B^a \to e^a\,. \label{e}
\end{equation}
Here $D$ is the covariant derivative of a linear connection $A$, which need not be flat. The 1-form $e^a$ is translation invariant, and a vector under the linear group. Where nondegenerate, it is the frame field $h^a{}_\mu$ of eq.~\eqref{h}. The requirement $\gamma^*\tilde\omega=\omega+\theta$ of section~\ref{sec:trans} corresponds to $\chi^a=0$ and $B^a=e^a$, and eq.~\eqref{h} is obtained from it by a translation. The translations act along the fibres of $\beta$: they change only the pair $(\chi^a,B^a)$, and leave invariant the frame and every field on $LM$. A translation-invariant action depends on $\chi^a$ and $B^a$ only through $e^a$.

The torsion of the frame~\eqref{e} is
\begin{equation}
T^a = De^a = DB^a + F^a{}_b\,\chi^b\,, \label{T}
\end{equation}
where $F^a{}_b$ is the curvature of $A$~\cite{Koivisto:2019ejt}. There are two pure cases.
(i) $F^a{}_b=0$. This is the case in TEGR. The connection is flat, $A=\hat\omega$, and its field equations hold identically. The dynamics is carried by the translation-invariant frame $e^a$, rather than by the potential of an independent translational gauge symmetry.
(ii) $B^a=0$. Relative to the resulting linear reduction of the affine connection, the affine field $\chi^a$ becomes a vector field with $e^a=D\chi^a$ and $T^a=F^a{}_b\chi^b$. In this case $\chi^a$ is Cartan's generalised radius vector~\cite{Cartan:1986} (see, e.g., ref.~\cite{Mielke:1993gn}). The construction can equally be formulated directly on a principal bundle with a linear structure group, as in section~\ref{sec:gauge}, and then no translations are introduced in the first place.

The objection of ref.~\cite{Brezina:2025dbc} is that a connection can vanish in some gauge, while a frame cannot. But $e^a$ is not the translational potential $B^a$, and its nondegeneracy is independent of the translation. Moreover, $B^a$ itself can be removed by a local translation only if $D\varepsilon^a=B^a$ is integrable, which requires $DB^a=F^a{}_b\,\varepsilon^b$. In case (i) this is $T^a=DB^a=0$, the vanishing of the translational field strength. This is the example of a vanishing connection given in ref.~\cite{Brezina:2025dbc}, and there $e^a=D(\chi^a+\varepsilon^a)$ is the nondegenerate frame of Minkowski space when $\chi^a+\varepsilon^a$ is its position vector.\footnote{In symmetric teleparallel gravity~\cite{BeltranJimenez:2017tkd}, both $F^a{}_b$ and $T^a$ vanish also in the presence of gravity. Then $B^a$ is pure gauge, and the frame is $e^a=D\xi^a$, where $\xi^a$ are the coordinates in which the connection vanishes.} That the right-hand side of eq.~(\ref{h}) is a covariant derivative therefore does not prevent the left-hand side from being a frame field. The translations drop out of the frame, and the linear group remains.

\section{Kinematical and dynamical soldering}\label{sec:gauge}

Reference~\cite{Brezina:2025dbc} denies the linear group the status of a gauge group. Its section~2 speaks of ``the common misunderstanding occurring when the structure group GL(4,$\mathbb{R}$) acting on $LM$ (or SO(1,3) on $OM$) is referred to as the gauge group'', where $OM$ is the bundle of orthonormal frames, and the conclusions apply the same framework to ``general relativity and other classical gauge theories of gravity''. The reason is the canonical 1-form $\theta$ of the frame bundle. It is given with the manifold, and is therefore an absolute element. A vertical automorphism $u$, given by an equivariant $G$-valued function $S$, acts as $u^*\theta=S^{-1}\theta$, so only the identity preserves it, and $\G_0$ is trivial. This can be called a \emph{kinematical soldering}. On the affine bundle of section~\ref{sec:trans} the soldering is likewise kinematical, and $\G_0$ consists of the local translations unless the origin is fixed.

A different gauge structure arises if the soldering is dynamical. Let $P$ be a principal $G$-bundle over an $n$-dimensional manifold $M$, and $\rho$ a representation of $G$ on $\mathbb{R}^n$. No relation of $P$ to the tangent bundle is assumed. Let $A$ be a connection on $P$ and $\Phi:P\to\mathbb{R}^n$ an equivariant function, $\Phi(pg)=\rho(g^{-1})\Phi(p)$. The 1-form $\theta=D\Phi$ is horizontal and equivariant. Where it is nondegenerate, $\theta_p$ defines an isomorphism $T_{\pi(p)}M\to\mathbb{R}^n$. Its inverse is a frame $f(p)$, and $f(pg)=f(p)\rho(g)$. On the nondegenerate locus, $f$ thus identifies $P/\ker\rho$ with a $\rho(G)$-structure in $LM$, and $\theta$ is the pullback of the canonical 1-form~\cite{Kobayashi:1963}. Its torsion is $D\theta=\rho'(F)\Phi$, where $\rho'$ is the representation of the Lie algebra.

This is a \emph{dynamical soldering}. A dynamical soldering form is known from Cartan geometry, where it is part of a connection of a larger group, as in the well-known breaking of a de Sitter symmetry~\cite{Wilczek:1998ea,Westman:2013mf,Stelle:1979aj}. Here no larger group is needed, and the theory can remain well-defined where $D\Phi$ degenerates. The identification of the internal bundle with the tangent bundle is a consequence of the gravitational fields, rather than a prerequisite for their definition. The geometry is not the starting point of the gauge theory, but its dynamical realisation.

Suppose the theory of $A$ and $\Phi$ has no absolute elements. Then by Trautman's definition $\G=\mathrm{Aut}\,P$, and $\G_0=\mathrm{Aut}_0P$, the group of the vertical automorphisms, consists of the local $G$ transformations. They act as $\theta\to\rho(S^{-1})\theta$. The soldering form is a dynamical field, and it need not be invariant. The emergence of a frame bundle does not turn the soldering into an absolute element of the underlying theory. If $\rho(G)$ preserves a nondegenerate symmetric bilinear form $\eta$ on $\mathbb{R}^n$, the metric is $\eta(\theta,\theta)$ where $\theta$ is nondegenerate. A vertical automorphism leaves it unchanged, and an automorphism covering a diffeomorphism $v$ acts on it by the pullback $v^*$. On the metric and other $\G_0$-invariant fields, the action of the gauge group thus factors through the quotient $\G/\G_0$, the group of the diffeomorphisms that lift to $P$. It corresponds to the $\mathrm{Diff}\,M$ found on the frame bundle. Where the soldering is nondegenerate, the automorphisms that preserve it are the symmetries of the induced geometry. They project to automorphisms of the induced $\rho(G)$-structure and hence to isometries of the metric, and the vertical ones among them take values in the kernel of $\rho$. Table~\ref{tab} compares the general cases.

\begin{table}[t]
\centering\small\setlength{\tabcolsep}{4pt}
\begin{tabular}{lcccc}
\hline
 & Yang--Mills & \multicolumn{2}{c}{kinematical soldering} & dynamical soldering \\
 & & frame bundle & affine torsor & \\ \hline
absolute element & $\eta_{\mu\nu}$ & $\theta$ & $\beta^*\theta$ & none \\
$\G_0$ & local $G$ & trivial & local translations & local $G$ \\
$\G/\G_0$ & Poincar\'e & $\mathrm{Diff}\,M$ & $\mathrm{Diff}\,M$ & $\mathrm{Diff}\,M$ \\
local $G$ & gauge & frame transformation & translations: gauge & gauge \\
\hline
\end{tabular}
\caption{Gauge structure in Trautman's framework. In the first column $\eta_{\mu\nu}$ is the Minkowski metric. The second column is the result of refs.~\cite{Trautman:1979mf,Brezina:2025dbc} on the frame bundle. The third column is the affine bundle without a fixed origin, where the affine tangent spaces are torsors of the translation group and the linear transformations remain frame transformations. Fixing the origin as an absolute element returns the second column. In the last column $\mathrm{Diff}\,M$ stands for the diffeomorphisms that lift to $P$, and $G=\mathrm{Spin}(4)$ in the example.}\label{tab}
\end{table}

The Spin(4) gauge theory is an explicit example. Then $G=\mathrm{Spin}(4)$, $n=4$, and $\rho$ is the vector representation, with kernel $\mathbb{Z}_2$. In a local section, $\Phi$ is represented by the field $\phi^a$~\cite{Koivisto:2025ryb}. The frame is $e^a=\sqrt{\kappa}D\phi^a$, where the constant $\kappa$ sets the unit of length. Up to normalisation, this realises case (ii) of section~\ref{sec:radius} directly on a linear principal bundle, and the torsion is eq.~\eqref{T} with $B^a=0$. In (anti-)de Sitter gauge theory~\cite{Wilczek:1998ea,Westman:2013mf,Stelle:1979aj} the potential $B^a$ returns as the connection of the rotations into an extra dimension.

The field equations follow from the $\mathrm{Spin}(4)$-invariant quadratic action~\cite{Zlosnik:2018qvg,Koivisto:2025ryb},
\begin{equation}
I = -\int \phi^a\phi^b F^c{}_b\wedge\left(g_+\,{}^+F_{ac} - g_-\,{}^-F_{ac}\right)\,, \label{action}
\end{equation}
where $g_\pm$ are the coupling constants of the self-dual and anti-self-dual parts ${}^\pm F^{ab}$ of the field strength. The action contains no metric and no frame. There are no absolute elements, so $\G=\mathrm{Aut}\,P$ and the pure gauge group is the local $\mathrm{Spin}(4)$. The original version used the Lorentz signature and $g_-=0$, for which the field equations in the broken phase\footnote{The field $\phi^a$ can be regarded as an order parameter. Only additional topological terms, such as $F^{ab}\wedge F_{ab}$, survive in the action at $\phi^a=0$, realising an ``unbroken phase'' of gravity, cf. ref.~\cite{Witten:1988hc}.} $\phi^a\neq 0$ recover the Einstein equations with a dust-like component~\cite{Zlosnik:2018qvg}. With the compact group the form $\delta_{ab}e^ae^b$ is positive definite where the frame is nondegenerate, and the Lorentzian metric is obtained by a Wick rotation of the proper-time direction selected by $\phi^a$~\cite{Koivisto:2025ryb}.

Matter is described by spinors, which carry a representation of the homogeneous spin group, without internal translations~\cite{Weyl:1929fm}. Spin is thus the charge of the gauge symmetry, whereas energy and momentum couple only through the symmetry-breaking field $\phi^a$~\cite{Koivisto:2025ryb}.

\section{A physical interpretation of teleparallel gravity}\label{sec:tele}

Teleparallel gravity, as a theory defined on the frame bundle, is an entirely different matter. There the structure group contains no translations, so the interpretation of teleparallel gravity as a gauge theory of translations is trivially excluded. As noted in ref.~\cite{Brezina:2025dbc}, Trautman's result~\cite{Trautman:1979mf} excludes a gauge symmetry of the linear group as well. A vertical automorphism maps a frame field to another, $e^a\to\Lambda^a{}_b(x)\,e^b$. Since it does not preserve the canonical 1-form, it is not a gauge transformation in Trautman's sense, but has been distinguished in the context of teleparallel gravity as a \emph{frame transformation}~\cite{Koivisto:2022int}. Applied to the frame alone, it changes the physical reference: the state of motion of the observers, their notion of simultaneity and their standards of time and length. In the frame formulation of Einstein's theory, which reduces to TEGR in an orthonormal frame, the metric and the frame are independent variables~\cite{Koivisto:2026can}, and $\Lambda^a{}_b$ can thus be a general linear transformation. The frame enters the action only through a boundary term, leaving the Einstein equations unchanged but determining the energy--momentum current\footnote{An original motivation for reviving Einstein's teleparallelism~\cite{Einstein:1928} was to use the tetrad to define the energy and momentum of the gravitational field~\cite{Moller:1961} (see also refs.~\cite{Maluf:1995re,Maluf:2007qq}).} and the Hamiltonian surface charges~\cite{Koivisto:2026ham}. It thereby provides physical boundary degrees of freedom (edge modes~\cite{Donnelly:2016auv}) in Einstein gravity~\cite{Koivisto:2026xsci}. The triviality of the pure gauge group is therefore not a shortcoming, but in teleparallel gravity reflects the physical role of the frame under a kinematical soldering.

\section{Conclusion}

The frame can be consistently obtained as a covariant derivative, contrary to the claim of ref.~\cite{Brezina:2025dbc}. Its argument for the triviality of the internal gauge group relies on the soldering being imposed as an absolute element and, in the affine formulation, on a choice of connection that introduces the origin as a second absolute element. From the principal bundle viewpoint, such a kinematical soldering precludes an internal gauge symmetry of the linear group. With a dynamical soldering and no absolute elements, the pure gauge group is the local structure group, by Trautman's definition. Utiyama~\cite{Utiyama:1956sy}, Kibble~\cite{Kibble:1961ba} and Yang~\cite{Yang:1974kj} sought to formulate gravitation in accordance with Weyl's gauge principle~\cite{Weyl:1929fm}, with no separate gauge potential for internal translations, which do not act on spinors. A dynamical soldering provides such a formulation, and with Spin(4) the structure group is compact and semisimple.

Teleparallel gravity, defined on the frame bundle, has no internal gauge symmetry in Trautman's sense. It then has an interpretation as a theory of physical reference frames. The conceptual lesson is common to both solderings: energy and momentum are not charges carried by matter under an internal gauge symmetry, and their definition requires a reference. With a kinematical soldering, the frame can provide the reference, since a change of frame is not a gauge redundancy. With a dynamical soldering, as in the Spin(4) theory, the charge of the gauge symmetry is spin, whereas energy and momentum couple only through the symmetry-breaking field from which the frame derives. The lesson can be understood as a reflection of the equivalence principle, which distinguishes gravity, even as a gauge theory, from the interactions of particle physics.

\acknowledgments

This work was supported by the Estonian Research Council grants PRG2608 ``Space-Time-Matter'', CoE TK202 ``Foundations of the Universe'', TARISTU24-TK3 and TARISTU24-TK10.

\end{document}